\documentclass[
    aps,
    pre,
    11pt,
    onecolumn,
    notitlepage,
    nofootinbib
]{revtex4-2}

\usepackage{graphicx}
\usepackage{amsmath,amssymb}
\usepackage{algorithm}
\usepackage{algpseudocode}
\usepackage{xcolor}
\usepackage[rightcaption]{sidecap}
\usepackage{wrapfig}
\usepackage{comment}
\usepackage[normalem]{ulem}
\usepackage{tikz}
\usepackage{booktabs}
\usepackage{multirow}
\usetikzlibrary{matrix, positioning, arrows.meta, calc}
\usepackage{amsmath}
\usepackage{hyperref}
\makeatletter
\newcounter{algorithm@type}
\makeatother

\begin{document}

\title{A microcanonical approach to statistical validation of weighted networks}

\author{Giuseppe Glaviano}
\author{Salvatore Miccichè}
\affiliation{Dipartimento di Fisica e Chimica - Emilio Segrè, Università degli Studi di Palermo, Viale delle Scienze, Ed. 18, 90128, Palermo, Italy}

\begin{abstract}
    In the study of real-world complex systems, identifying the statistically significant links that constitute the network backbone is a crucial task for distinguishing meaningful signals from random noise. To extract the backbone of a network, the observed graph is typically compared with a null model that preserves certain properties of the original network, usually the degree and strength sequences. Over the last decade, several canonical models have been developed that preserve a given set of constraints only on average. Among their applications, they have also been used to identify statistically significant links. In this work, we propose a microcanonical method based on Monte Carlo estimation to validate a network by constructing an ensemble of random graphs that exactly preserve the imposed constraints. One of the key points of this work is the estimation of the optimal sample size required for statistical link validation. We compare the results of this method with those obtained using canonical models, showing that the extracted backbones can differ significantly, especially for relatively small networks. We test this method using null hypotheses that preserve either the strength sequence alone or both the strength and degree sequences simultaneously. Nevertheless, this validation procedure can be considered a more general framework, applicable to any microcanonical null hypothesis with a given set of constraints.
\end{abstract}

\maketitle

\section{Introduction}
In the study of complex systems, networks are widely used to represent interactions among entities. However, the resulting networks can often be too dense, containing numerous links that arise from random fluctuations, making it difficult to distinguish meaningful signals from noise. For this reason, starting in 2009, methods such as the disparity filter \cite{serrano2009extracting} have been developed to extract the so-called \textit{backbone}, a network containing the same nodes as the original one but only a subset of links identified as statistically significant.

In 2011, another approach was proposed for the statistical validation of links in the projection of binary bipartite networks \cite{tumminello2011statistically}. The main difference between this approach and the disparity filter is that the former relies on the hypergeometric distribution to compute $p$-values, taking into account global information about the network rather than relying only on local properties. 

In this work, we focus on the statistical validation of links in weighted networks under null hypotheses that preserve either the strength sequence alone or both the degree and strength sequences simultaneously. This problem has already been addressed using several canonical models that preserve a given set of constraints on average \cite{park2004statistical, cimini2019statistical}. The Enhanced Configuration Model (ECM), introduced in \cite{mastrandrea2014enhanced}, which simultaneously preserves the degree and strength sequences on average, has also been used for the purpose of extracting network backbones \cite{gemmetto2017irreducible}. Another model employed for statistical link validation is the Bipartite Weighted Configuration Model (BiWCM), which preserves the strength sequences of both node sets on average in bipartite networks \cite{saracco2015randomizing, saracco2017inferring, bruno2023inferring}.

In contrast to canonical models, there exists a class of algorithms that generate ensembles of randomized graphs in which each realization exactly preserves a given set of constraints. For binary networks, the most commonly preserved constraint is the degree sequence \cite{maslov2002specificity, strona2014fast, godard2022fastball}, while for weighted networks, it is often the strength sequence \cite{zlatic2009rich, ansmann2011constrained}.

In this work, we introduce a general procedure for employing microcanonical algorithms for the purpose of statistical link validation. We apply this procedure using four different microcanonical methods: Weighted Strength Transfer (WEST) \cite{glaviano2026west}, which preserves the strength sequence of one-mode networks, and its bipartite generalization, BiWEST; and Weighted Edge Swap (WES) and its bipartite counterpart, BiWES, which generate randomized graphs that simultaneously preserve the degree and strength sequences \cite{glaviano2026unbiased}. The paper is organized as follows. In Section \ref{sec:metodology}, we describe how an algorithm for randomizing weighted networks can be used to compute $p$-values. In Section \ref{sec:sample_size}, we derive the optimal sample size required to estimate the $p$-values within a prescribed error threshold. Finally, in Section \ref{sec:results}, we compare the backbones obtained using the proposed microcanonical methodology with those obtained using canonical methods.

\section{Methodology} \label{sec:metodology}

In many previous studies, statistically validated links are identified by comparing the observed network with a null model that preserves specific properties of the original network. Typically, these models preserve either the strength sequence alone \cite{bruno2023inferring} or both the degree and strength sequences simultaneously \cite{cimini2019statistical, marcaccioli2019polya}. To identify statistically significant links in a network, a common approach is to compute a matrix of $p$-values, $\mathcal{P}$, whose entry $\mathcal{P}_{ij}$ is the probability, under the null model, of observing a weight at least as large as the observed weight $A_{ij}^{(\mathrm{obs})}$\cite{bruno2023inferring, marcaccioli2019polya, neal2021comparing, tumminello2011statistically}:

\begin{equation}
    \mathcal{P}_{ij} =
    \begin{cases}
        \Pr\left(A_{ij}^{(r)} \geq A_{ij}^{(\mathrm{obs})}\right),
        & \text{if } A_{ij}^{(\mathrm{obs})} > 0, \\[4pt]
        1, & \text{if } A_{ij}^{(\mathrm{obs})} = 0.
    \end{cases}
\end{equation}

In this way, we associate each link in the network with a $p$-value. A link is considered statistically significant if its associated $p$-value is smaller than a predefined significance threshold $\alpha$. However, in most cases, we are not interested in determining whether a single link is statistically significant, but rather in identifying the set of all statistically significant links that form the so-called network backbone. This leads to the multiple comparisons problem, which requires applying a correction to the $p$-values (or, equivalently, to the significance threshold) to reduce the risk of false positives.

One of the most conservative approaches is the Bonferroni correction, which consists of dividing the significance threshold by the total number of tests performed, in this case, the number of observed links. Accordingly, using the Bonferroni correction, a link is considered statistically significant only if

\begin{equation}
\mathcal{P}_{ij} < \frac{\alpha}{|E|}=\alpha_b ,
\label{eq:bonf}
\end{equation}

where $|E|$ denotes the number of links in the original network. An alternative approach is the False Discovery Rate (FDR) correction proposed by Benjamini and Hochberg \cite{benjamini1995controlling}, which is considerably less conservative than the Bonferroni correction \cite{bongiorno2017core}.

Following this approach, in this section we describe a procedure for estimating the matrix $\mathcal{P}$ through Monte Carlo sampling of random graphs that exactly satisfy a given set of constraints. Even though this method can be theoretically applied to any microcanonical null model, we consider four microcanonical methods: WEST and BiWEST, which preserve the strength sequence in weighted one-mode and bipartite networks, respectively, and WES and BiWES, which preserve both the degree and strength sequences in weighted one-mode and bipartite networks, respectively \cite{glaviano2026unbiased}. 

To estimate the matrix $\mathcal{P}$, we generate $N_{run}$ independent random graphs from the null model and define a counting matrix $C$, whose entry $C_{ij}$ records how many times the sampled weight is at least as large as the observed weight. To obtain the matrix $\mathcal{P}$ it is sufficient to divide the counting matrix $C$ by the number of realizations $N_{run}$

\begin{equation}
    \mathcal{P} = \frac{C}{N_{run}}
    \label{eq:pval_matrix}
\end{equation}

\begin{figure}[ht]
    \centering
    \includegraphics[width=\textwidth]{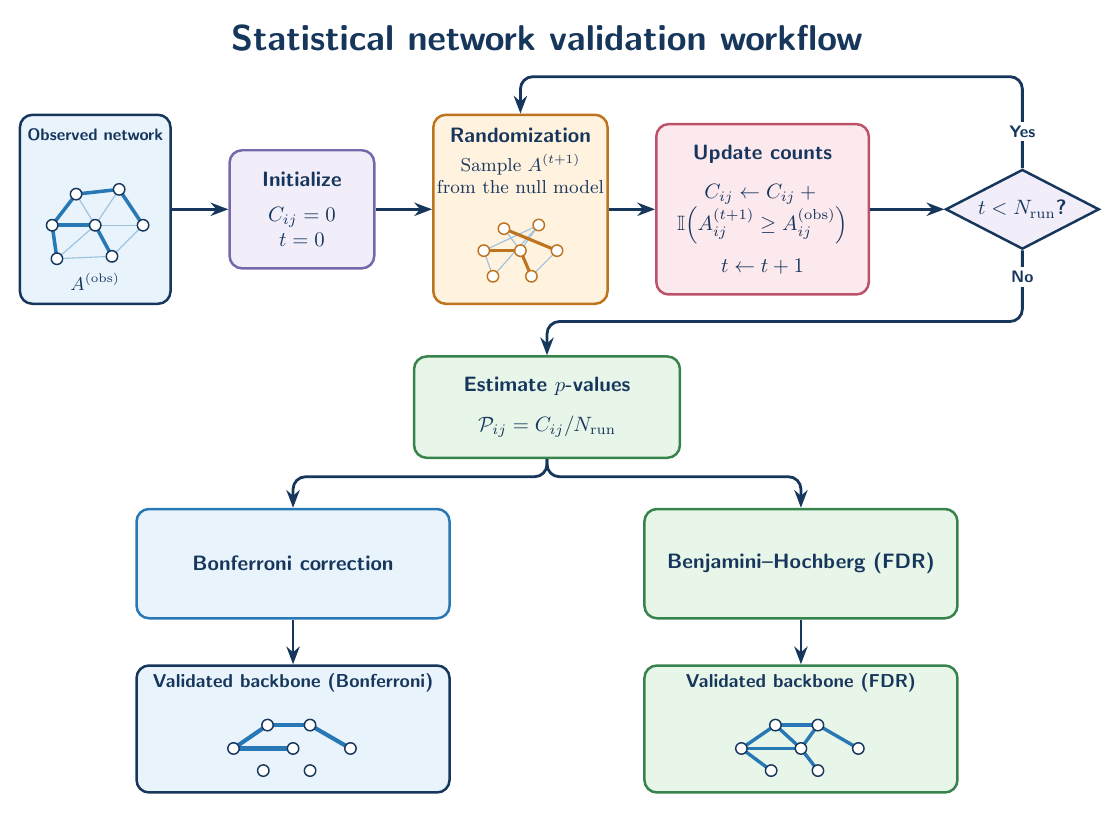}
    \caption{Statistical network validation workflow.
Here, $\mathbb{I}(\cdot)$ denotes the indicator function,
which equals 1 if the condition is satisfied and 0 otherwise.}
    \label{fig:flux}
\end{figure}

In Fig. \ref{fig:flux}, we present a flowchart summarizing the procedure used to extract the statistically validated backbone of a network. However, this approach raises two key methodological questions that need to be addressed:

\begin{enumerate}
    \item The number of swap moves that must be performed before sampling each single graph
    \item The number of graphs to sample $N_{run}$.
\end{enumerate}

Microcanonical models can be implemented using Markov Chain Monte Carlo (MCMC) methods, where the states of the Markov chain correspond to all graphs $G$ belonging to the ensemble $\mathcal{G}$ of graphs satisfying a given set of constraints. Starting from a real-world network $G$, a microcanonical algorithm performs $T$ randomization moves, generating a random walk through the configuration space. After $T$ steps, the algorithm is stopped, and a single graph is sampled.

If the underlying Markov chain is ergodic and has a symmetric transition matrix, its stationary distribution is uniform over $\mathcal{G}$. Therefore, after a sufficiently large number of steps, the algorithm can achieve unbiased sampling, meaning that every graph in $\mathcal{G}$ is sampled with equal probability. The number of steps $T$ required for the Markov chain to approach its stationary distribution is commonly referred to as the \textit{mixing time}. In our previous work \cite{glaviano2026unbiased}, we investigated the mixing times of both the WEST and BiWES algorithms using the Neal stopping rule \cite{neal2025stopping} and an additional heuristic method. Our results show that $T =30|E|$ steps are sufficient to estimate the $p$-value matrix $\mathcal{P}$, where $|E|$ denotes the number of links in the original network. In that work, we showed that further increasing the number of randomization steps does not significantly affect the estimation of the matrix $\mathcal{P}$.

\subsection{Deriving the optimal sample size} \label{sec:sample_size}
Having established the number of randomization steps required to obtain an unbiased sample, the second parameter to consider is the number of sampled graphs $N_{run}$. In fact, even if the sampling procedure is perfectly unbiased, the estimation of the matrix $\mathcal{P}$ relies on a Monte Carlo simulation, in which we count how many times the randomized weight of each link is greater than or equal to its observed weight. The precision of this kind of Monte Carlo estimation depends strictly on the number of collected samples. In the following, we show the ideal number of random samples required for the task of statistical validation. 

We can formally define the matrix $\mathcal{P}^{True}$, which is the exact $p$-value matrix that we want to estimate. Let us consider a single entry $\mathcal{P}_{ij}^{True}$. If we generate an unbiased sample of $N_{run}$ randomized graphs, the probability of observing $C_{ij}$ successes in $N_{run}$ trials follows a binomial distribution:

\begin{equation}
\mathbb{P}(C_{ij} \mid N_{run}, \mathcal{P}_{ij}^{True}) =
\binom{N_{\text{run}}}{C_{ij}}
\left( \mathcal{P}_{ij}^{True} \right)^{C_{ij}}
\left(1-\mathcal{P}_{ij}^{True}\right)^{N_{run}-C_{ij}}.
\end{equation}

Accordingly, the expected value and variance of the counting variable $C_{ij}$ are

\begin{equation}
    \mathbb{E}[C_{ij}] = \mathcal{P}_{ij}^{True} \, N_{run}
    \label{eq:count_average}
\end{equation}
\begin{equation}
    \mathrm{Var}[C_{ij}] =
    N_{run} \, \mathcal{P}_{ij}^{True}
    \left(1-\mathcal{P}_{ij}^{True}\right).
    \label{eq:counting_var}
\end{equation}

Using the definition of the p-value matrix $\mathcal{P}$ given in Eq.\ref{eq:pval_matrix}, together with the property $\mathrm{Var}[kX] = k^2 \mathrm{Var}[X]$, we obtain the mean and standard deviation of $\mathcal{P}_{ij}$ as
\begin{equation}
     \mathbb{E}[\mathcal{P}_{ij}] = \mathcal{P}_{ij}^{True},
\end{equation}
\begin{equation}
    \sigma[\mathcal{P}_{ij}] =
    \sqrt{\mathrm{Var}[\mathcal{P}_{ij}]} =
    \sqrt{\frac{\mathcal{P}_{ij}^{True}
    \left(1-\mathcal{P}_{ij}^{True}\right)}{N_{run}}}.
\end{equation}

Therefore, the standard relative error due to the finite number of realizations can be written as
\begin{equation}
    \delta \mathcal{P}_{ij} = \frac{\sigma[\mathcal{P}_{ij}]}{\mathrm{E}[\mathcal{P}_{ij}]}=
    \frac{1}{\mathcal{P}_{ij}^{True}}
    \sqrt{\frac{\mathcal{P}_{ij}^{True}
    \left(1-\mathcal{P}_{ij}^{True}\right)}{N_{run}}}
    \label{eq:error}
\end{equation}

Although we estimate the full $p$-value matrix, the relative error is largest in the small-$p$-value regime, which is also the most critical for statistical validation near the Bonferroni threshold in Equation \ref{eq:bonf}. In this regime ($\mathcal{P}_{ij}^{True} \ll 1$), we can approximate $1 - \mathcal{P}_{ij}^{True} \approx 1$, and Equation \ref{eq:error} simplifies to:

\begin{equation}
    \delta \mathcal{P}_{ij} \approx \frac{1}{\sqrt{\mathcal{P}_{ij}^{True}N_{run}}}
    \label{eq:err_approx}
\end{equation}

Equation \ref{eq:err_approx} shows that the lower the $p$-value that we have to estimate, the greater must be the number of sampled graphs. This implies that measuring a very small p-value with high accuracy requires an enormous number of realizations of randomized networks, and consequently a prohibitive computational cost. However, for the purpose of statistical validation, we do not need a precise estimate of $\mathcal{P}_{ij}^{True}$ across its entire domain; rather, we need a \textbf{useful} estimate that allows us to distinguish with high confidence whether $\mathcal{P}_{ij}^{True} < \alpha_{b}$. The critical region where high precision is mandatory is when $\mathcal{P}_{ij}^{True} \approx \alpha_b$, so we can tune the number of simulations $N_{run}$ to ensure that the relative error remains within an acceptable tolerance $r$. By substituting $\delta \mathcal{P}_{ij} = r$ and $\mathcal{P}_{ij}^{True} \approx \alpha_b$ into Eq. \ref{eq:err_approx}, we derive the optimal sample size:
\begin{equation}
    N_{\text{run}} = \frac{1}{\alpha_br^2}.
    \label{eq:sample}
\end{equation}

By choosing $N_{run}$ with this criterion, we can determine when a link is validated using the counting matrix $ C$. If we use the Bonferroni correction, a link is validated only if 
\[
\mathcal{P}_{ij} < \alpha_b \rightarrow \frac{C_{ij}}{N_{run}}< \alpha_b
\]

By substituting Eq. \ref{eq:sample} we obtain that a link is validated only if 

\begin{equation}
    C_{ij} < \frac{1}{r^2}
\end{equation}

Let us define the true value of a p-value as $\mathcal{P}_{ij}^{True} =  \beta \alpha_b$, where $\beta\in\left]0, \frac{1}{\alpha_b}\right]$. Using Equations \ref{eq:count_average} and \ref{eq:counting_var}, we can compute the expected number of counts and the standard deviation for a generic p-value $\mathcal{P}_{ij}^{True}$.

\begin{equation}
    \mu_{ij} = \frac{\beta}{r^2}, \ \ \ \ \ \sigma_{ij} =\frac{\sqrt{\beta}}{r}
\end{equation} 

The Z-score, measuring the distance between the expected count and the decision threshold $\frac{1}{r^2}$ in units of standard deviation, is given by: 
\begin{equation}
Z(\beta, r) = \frac{\frac{1}{r^2} - \frac{\beta}{r^2}}{\frac{\sqrt{\beta}}{r}} = \frac{1 - \beta}{r\sqrt{\beta}}.
\end{equation}

This equation can be used to assess the robustness of our method. For a tolerance of $r = 0.1$ (corresponding to $N_{\mathrm{run}} \approx 100 / \alpha_b$), the uncertain region, defined by $|Z| < 1.96$, where the probability of misclassification exceeds $2.5\%$, is confined to the narrow interval $\beta \in [0.82,\,1.22]$. Outside this interval, the absolute value of the $Z$-score increases rapidly. For example, when the true $p$-value is $\mathcal{P}_{ij}^{True} = 0.5\alpha_b$, we obtain $|Z| \approx 7$, making the probability of misclassification extremely low.

The estimated $p$-value should therefore be interpreted as a \textbf{useful estimate} rather than an accurate reconstruction of the true $p$-value. Indeed, when $\mathcal{P}_{ij}^{True} \ll \alpha_b$, the estimator $\mathcal{P}_{ij}$ may not accurately reproduce the true $p$-value. Nevertheless, it remains sufficiently reliable to determine whether the corresponding link is statistically significant.

In the next section, we apply this microcanonical method to real-world networks using a significance level of $\alpha = 0.05$ and a tolerance of $r = 0.1$. Therefore, using Equation \ref{eq:sample} the statistical validation is performed by sampling $N_{run} = 2000|E|$ graphs. We show that most of the estimated $p$-values lie outside the critical misclassification region, supporting the use of this microcanonical method as a reliable approach for extracting statistically validated network backbones. 

Finally, it is important to underline that if, instead of using the Bonferroni correction, we use the FDR correction, our method becomes more robust. In fact, considering how the FDR correction works, the final threshold $\alpha_{FDR}$ is considerably higher than the Bonferroni threshold, making the misclassification error due to Monte Carlo estimation negligible.

In terms of computational time complexity, the algorithm requires generating $N_{run} = a|E|$ randomized graphs, with each graph requiring $b|E|$ randomization moves. Assuming that each move can be performed in constant time, as is the case for all the microcanonical methods considered in this work, the overall time complexity of the validation method is $O(|E|^2)$. For our microcanonical methods, we recommend using $a = 2000$ and $b = 30$, which makes the method computationally expensive when the number of links exceeds approximately 10,000–20,000. Therefore, this approach is reasonably applicable to relatively small- and medium-sized networks. However, one of its main advantages is that it can be easily parallelized across multiple CPU cores, since independent graph randomization can be performed simultaneously on different cores.

\section{Results} \label{sec:results}
In this section, we analyze the results obtained using microcanonical null models and compare them with those obtained using standard canonical models based on exponential random graphs. We consider both one-mode and bipartite networks, using models that preserve either the degree and strength sequences simultaneously or only the strength sequence.

For one-mode networks, we use the WES algorithm, which preserves both degree and strength, and compare the resulting backbone with those obtained using the canonical ECM model, which preserves the same constraints on average, and WEST, a microcanonical algorithm that preserves only the strength sequence.

For bipartite networks, we compare the backbone obtained using BiWEST, a microcanonical model that preserves only the strength sequence, with those obtained using the canonical BiWCM model, which preserves the same constraint on average, and BiWES, another microcanonical model that simultaneously preserves the degree and strength of each node.

To solve the canonical ECM and compute the $p$-value matrices, we used the Python package NEMtropy \cite{vallarano2021fast, github_vallarano}, while for the model BiWCM we used the Python package \cite{github_bruno}.

To investigate the differences between the results obtained using different methods, we compare the corresponding p-value matrices $\mathcal{P}$ through scatter plots. Each link in the network is represented by a point with coordinates $(-\log_{10}(\mathcal{P}_{ij}^{x}), -\log_{10}(\mathcal{P}_{ij}^{y}))$, where the superscripts $x$ and $y$ identify the two validation methods being compared. We chose to represent the negative base-10 logarithm of the p-values to improve the readability of the plots, since the p-values associated with different links may differ by several orders of magnitude. The dotted diagonal line represents the identity line $x=y$; therefore, if the two methods produce similar results, the points should lie close to this line. We also draw two additional lines, one vertical and one horizontal, representing the Bonferroni or FDR significance thresholds, depending on the correction being used. For example, if $\alpha_b$ denotes the Bonferroni threshold, the two dotted lines are drawn at $-\log_{10}(\alpha_b)$ on the respective axes. Therefore, a link is considered statistically significant according to the method represented on the $x$-axis only if its corresponding point lies to the right of the vertical dotted line. On the other hand, a link is considered statistically significant according to the method represented on the $y$-axis only if its corresponding point lies above the horizontal dotted line.

\subsection {One-mode networks}
We tested the validation procedure on two different networks. The first is the well-known C. elegans neural network, which represents the neural connections of the nematode Caenorhabditis elegans \cite{watts1998collective}, composed of 297 nodes and 2148 links. All relevant data are available in \cite{skewed_celegansneural}

The second is an airport network where two airports $i$ and $j$ are connected by an edge with weight $w_{ij}$, representing the total number of flights departing from airport $i$ and arriving at airport $j$, or vice versa; the network includes 999 airports and 8295 links. Our database contains information on all flights that, even partially, cross the European Civil Aviation Conference (ECAC) airspace in 2017. Data are provided by EUROCONTROL, the European organization responsible for coordinating and planning air traffic management across Europe. The data were retrieved from the DDR2 historical data section \cite{eurocontrol_ddr2}. Almost every flight is associated with a unique identifier, consisting of the airline's ICAO code followed by a flight number. We first used these identifiers to identify the airlines operating the flights in our database. We then retained only scheduled, charter, and cargo flights operated by the identified airlines. In this paper, we consider the flights recorded on September 1, 2017.

\subsubsection{Comparison between ECM and WES}

\begin{figure}[ht]
    \centering
    \includegraphics[width=0.85\textwidth]{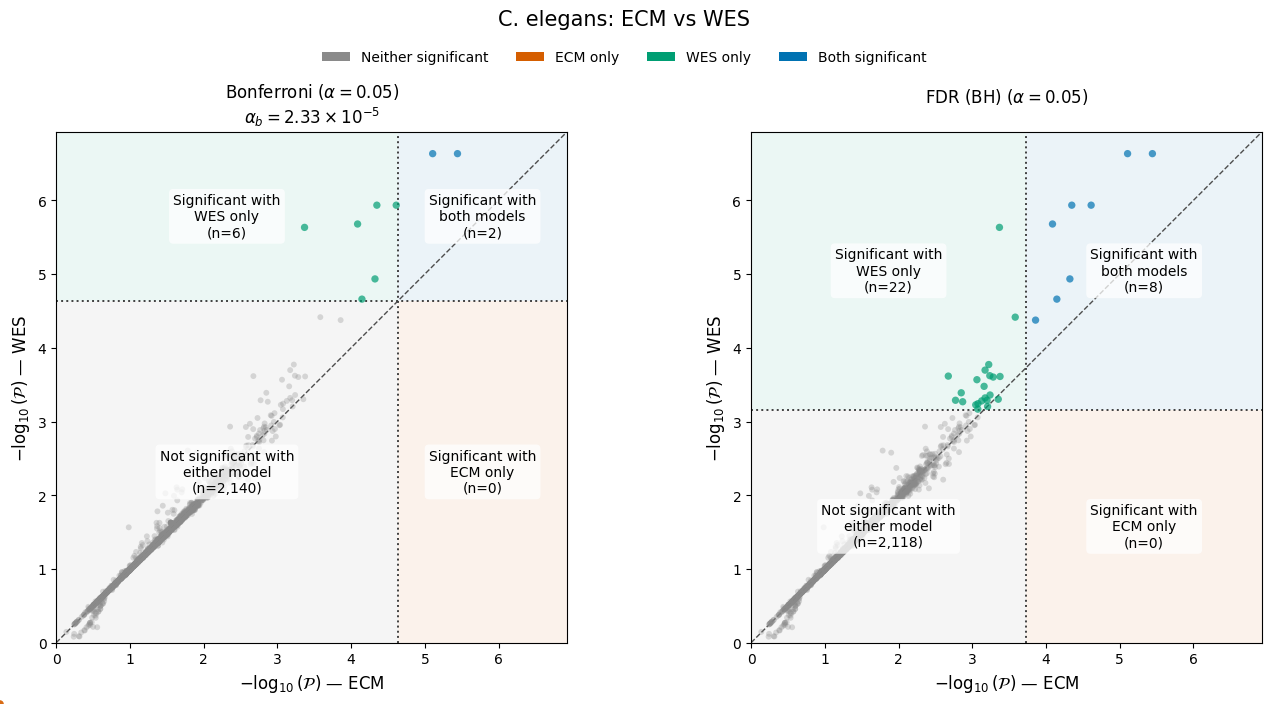}
    
    \vspace{0.3cm}
    
    \includegraphics[width=0.85\textwidth]{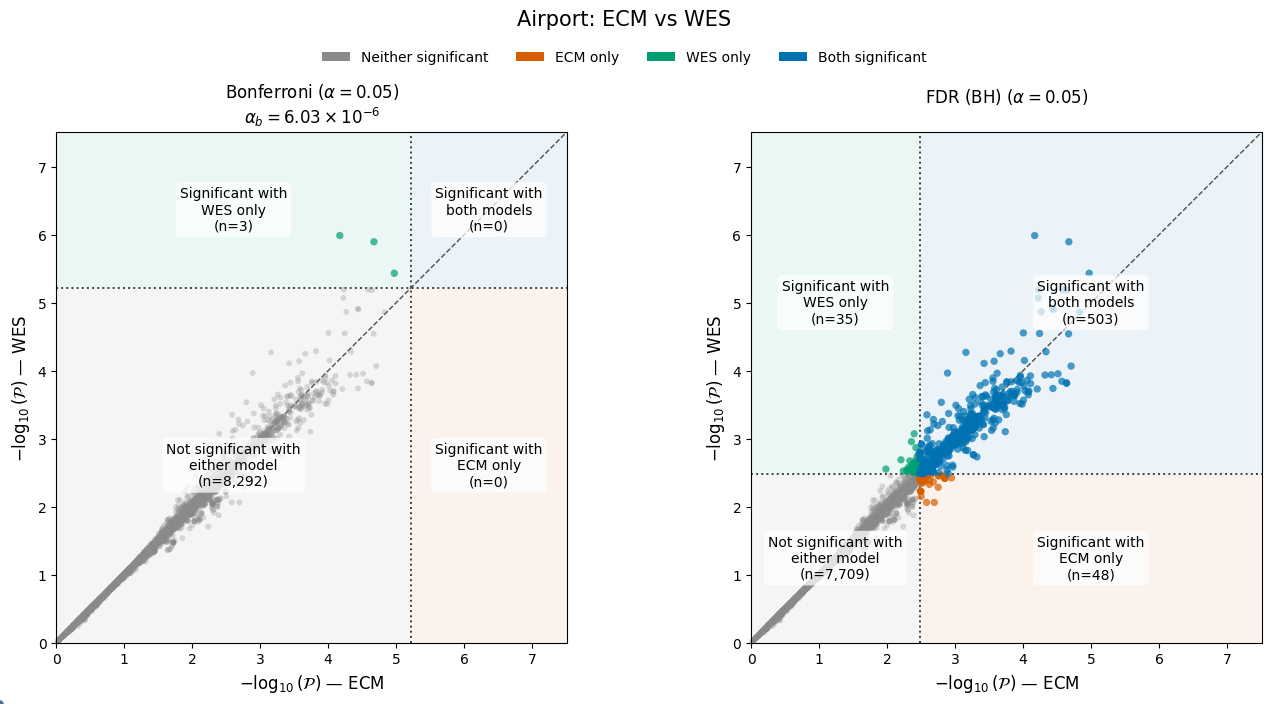}
    
    \caption{Comparison of the $p$-values obtained using the canonical ECM and the microcanonical WES model for the C. elegans (top) and Airport (bottom) networks. The panels on the left show the results under the Bonferroni correction ($\alpha=0.05$), with horizontal and vertical dotted lines indicating the Bonferroni threshold $\alpha_b$. The panels on the right show the results under the FDR correction ($\alpha=0.05$), where the dotted lines represent the FDR threshold. To preserve plot readability, any $p$-value smaller than $10^{-2} \alpha_b$ is graphically clamped and plotted at exactly $10^{-2} \alpha_b$.}
    \label{fig:celegans_ecm_wes}
\end{figure}

In Figure \ref{fig:celegans_ecm_wes}, we compare the canonical ECM model, which simultaneously preserves the degree and strength sequences, with WES, the microcanonical algorithm that preserves the same constraints exactly. The figure shows that, for relatively large $p$-values, the two methods produce almost identical results for each link. However, as the $p$-values obtained using WES approach the Bonferroni threshold, those obtained using ECM begin to differ significantly. Since these discrepancies can reach several orders of magnitude, they cannot be explained solely by Monte Carlo estimation errors. Instead, they are likely attributable to the non-convergence of the system of equations defining the ECM and to ensemble inequivalence. The Python package \cite{github_vallarano} allows the system of equations to be solved using three different methods: Newton, quasi-Newton, and fixed-point iteration. In \cite{vallarano2021fast}, the authors recommend using the Newton method. However, for both the C. elegans and airport networks, the Newton method remains stuck at a high gradient value and does not seem to converge, even after thousands of iterations. For this reason, we preferred to use the quasi-Newton method, which achieves better results in just a thousand iterations. Nevertheless, the solution did not meet the prescribed gradient tolerance of $10^{-8}$. For the C. elegans network, the gradient norm is approximately $|f(x)| \approx 3.2$, with an associated maximum absolute error in the constraints of 0.5. For the airport network, the gradient norm remains approximately $|f(x)| \approx 12$, with a maximum absolute error in the constraints of 0.6. 

\subsubsection{Comparison between WEST and WES}
\begin{figure}[ht]
    \centering
    \includegraphics[width=0.85\textwidth]{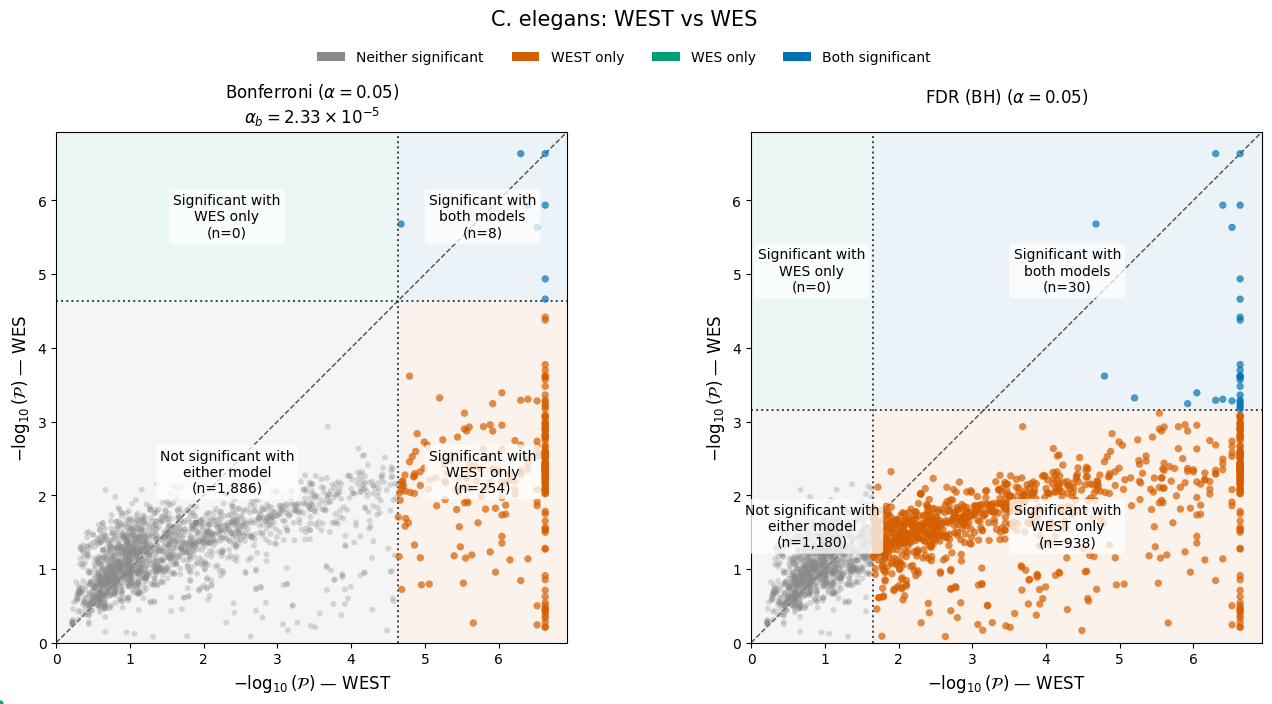}
    
    \vspace{0.3cm}
    
    \includegraphics[width=0.85\textwidth]{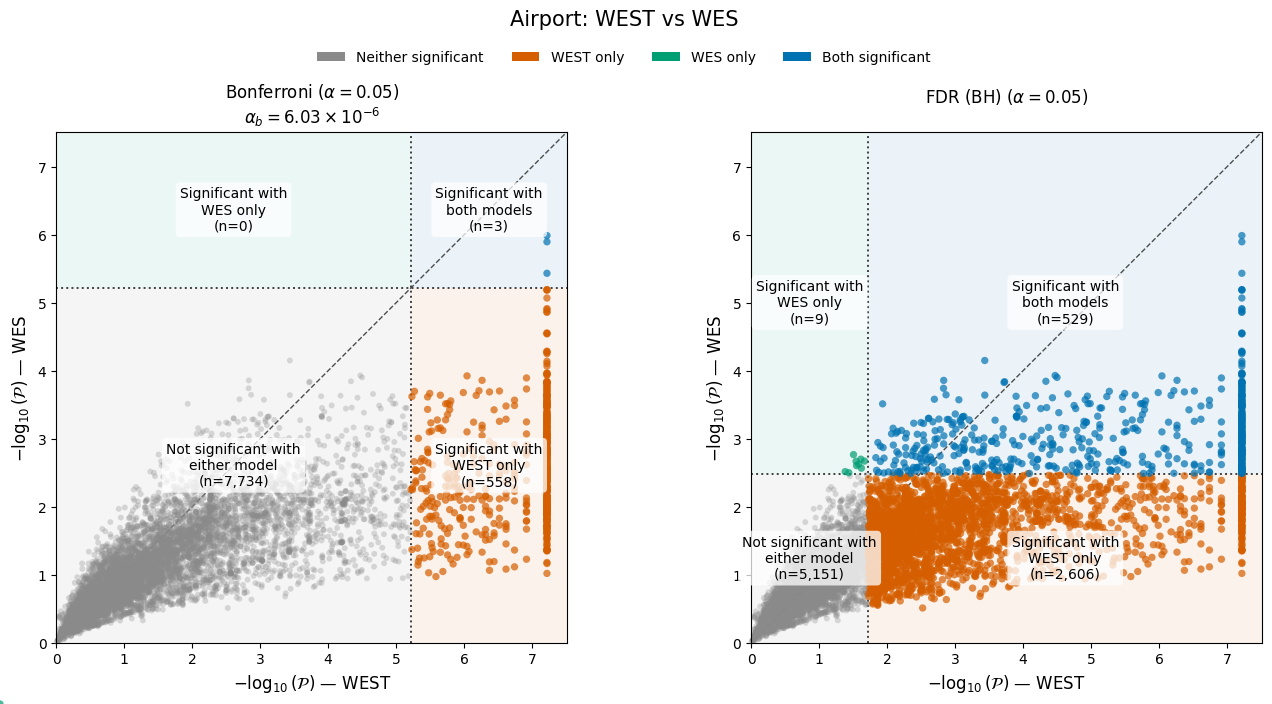}
    
    \caption{Comparison of the $p$-values obtained using the microcanonical WEST and WES models for the C. elegans (top) and Airport (bottom) networks. }
    \label{fig:west_vs_wes}
\end{figure}

For the C. elegans network, when using a null hypothesis that simultaneously preserves degree and strength, the extracted backbone contains only a few links under both Bonferroni and FDR corrections. In this context, it is worth comparing these results with those obtained using a method that relaxes the constraint on the degree sequence. In Figure \ref{fig:west_vs_wes}, we compare the $p$-values obtained with WEST and WES for both the C. elegans and airport networks. In this case, the points are not scattered around the dotted line $x = y$, as expected, since the two null hypotheses are different. Nevertheless, the two extracted backbones show some similarities. In fact, for both networks, when using the Bonferroni correction, the backbone extracted by WEST includes all the statistically validated links identified by WES, while also adding numerous additional links. When using the FDR correction, for the C. elegans network, all the links validated by WES are once again included in the backbone extracted by WEST. For the airport network, this is also almost entirely true, with the exception of 9 links that are validated exclusively by WES. In this sense, we can interpret the null hypothesis that simultaneously preserves both the strength and degree sequences as a more restrictive one.

To quantify more precisely the differences between the backbones obtained using different methods, we computed the Jaccard index between the sets of statistically validated links. Let $S_a$ and $S_b$ denote the sets of links validated by methods $a$ and $b$, respectively. The Jaccard index between these two sets is defined as:

\begin{equation}
    J_{ab} = \frac{|S_a \cap S_b|}{|S_a \cup S_b|}
    \label{eq:jaccard}
\end{equation}

In Table \ref{tab:jaccard_comparison_uni}, we report the Jaccard indices obtained by comparing the three different validation methods. Interestingly, the backbones obtained with WES and ECM differ significantly for the C. elegans network, with a Jaccard index of approximately 0.27 when using the FDR correction. In contrast, for the airport network, the Jaccard index reaches 0.86 under the same correction, indicating a much higher similarity between the two backbones. This effect may be related to the number of links in the network. Indeed, we observe a similar trend in bipartite networks, where the differences between canonical and microcanonical models become less pronounced as the number of links increases, at least in the context of statistical validation. 

Finally, it is important to note that microcanonical methods are considerably slower than canonical ones. In fact, computing the matrix $\mathcal{P}$ using the ECM model can take only a few minutes with the quasi-Newton method, although this approach does not guarantee that the system of equations is solved to the required precision. In contrast, generating a sample of $2000|E|$ randomized graphs can require hours or even days, depending mainly on the number of links in the network. As shown in Table \ref{tab:jaccard_comparison_uni}, the computational time required by WES is significantly higher than that required by WEST. For instance, in the case of the airport network, which contains approximately 9,000 links, computing the matrix $\mathcal{P}$ with the required precision took about 15 hours using WES, compared to only 3 hours using WEST. Both algorithms are implemented such that a single randomization move is performed in constant time. However, the constant factor is considerably higher for WES, since each move requires several additional checks. All simulations were performed in parallel using all 64 physical cores of an AMD Ryzen Threadripper PRO 5995WX processor. Parallelization was implemented by independently generating multiple randomized graph realizations simultaneously across the available cores, using the code provided in our GitHub repository \cite{github_glaviano}.

\begin{table}[htbp]
    \centering
    \renewcommand{\arraystretch}{1.5}
    \setlength{\tabcolsep}{9pt}
    \small

    \begin{tabular}{ll | ccc | cc}
        \toprule
        & & \multicolumn{3}{c}{Jaccard Index } 
        & \multicolumn{2}{c}{Runtime (Minutes)} \\
        \cmidrule(lr){3-5}
        \cmidrule(lr){6-7}
        Network & Correction
        & WES--WEST & WES--ECM & WEST--ECM
        & WES & WEST \\
        \midrule

        \multirow{2}{*}{\textit{C. elegans}}
        & Bonferroni & 0.030 & 0.25 & 0.0070
        & \multirow{2}{*}{63} & \multirow{2}{*}{6} \\
        & FDR & 0.031 & 0.27 & 0.0080
        & & \\

        \midrule

        \multirow{2}{*}{Airport}
        & Bonferroni & 0.0053 & 0.0000 & 0.0000
        & \multirow{2}{*}{918} & \multirow{2}{*}{190} \\
        & FDR & 0.17 & 0.86 & 0.17
        & & \\

        \bottomrule
    \end{tabular}

    \caption{Jaccard similarity indices between statistically
    validated links obtained with different null models
    under Bonferroni and FDR corrections. Computational
    times for the microcanonical methods WES and WEST
    are reported independently of the statistical correction.}
    \label{tab:jaccard_comparison_uni}
\end{table}

\subsection{Bipartite networks}

We also tested our microcanonical validation method on bipartite networks, considering two different datasets: the Kato plant–pollinator \cite{kato1990insect} network and the airport–company network. The plant–pollinator network consists of 91 plant species and 691 insect species, with approximately 1,200 links. Two nodes are connected if an insect was caught on a plant, and the weight of the link represents the number of insects recorded. The airport–company network consists of 999 airports and 617 airlines, with approximately 9,000 links. Two nodes are connected if an airline operates at a given airport, and the weight of the link represents the number of times that the airline operated at that airport. As in the previous analysis, we considered all flights that crossed ECAC airspace, even partially, on September 1, 2017, including only scheduled, charter, and cargo flights \cite{eurocontrol_ddr2}.

\begin{figure}[ht]
    \centering
    \includegraphics[width=0.85\textwidth]{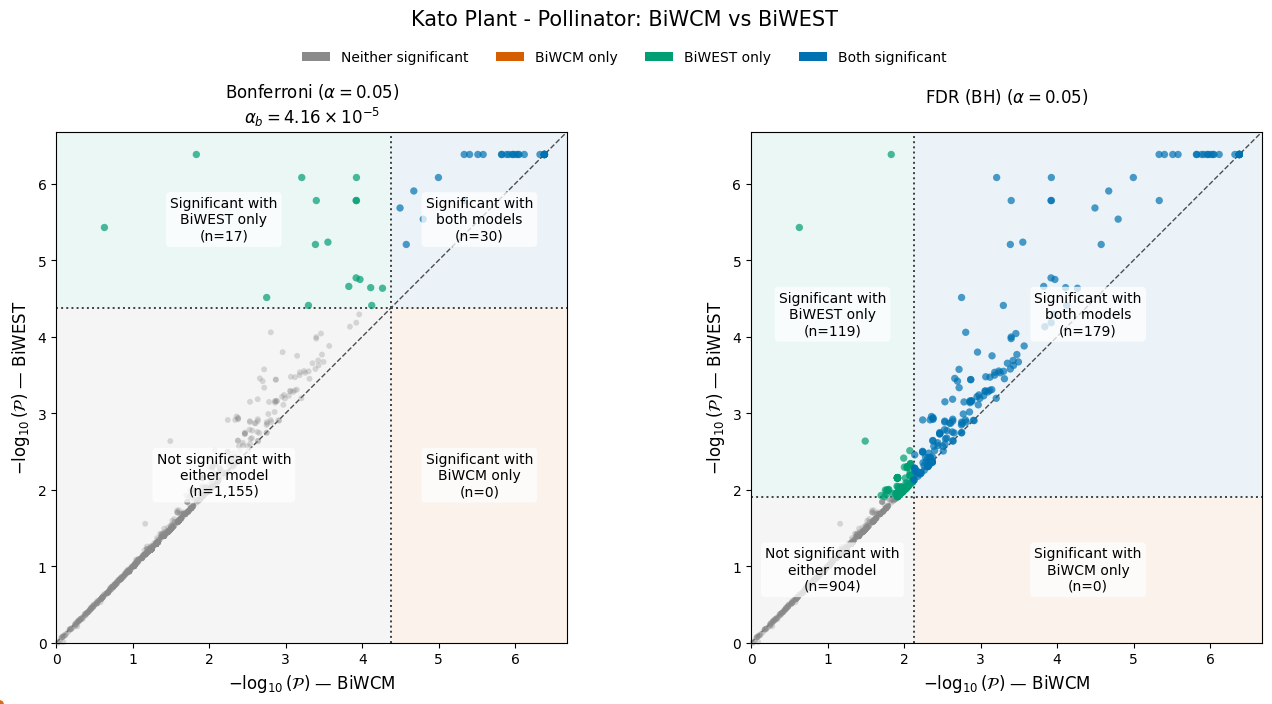}
    
    \vspace{0.3cm}
    
    \includegraphics[width=0.85\textwidth]{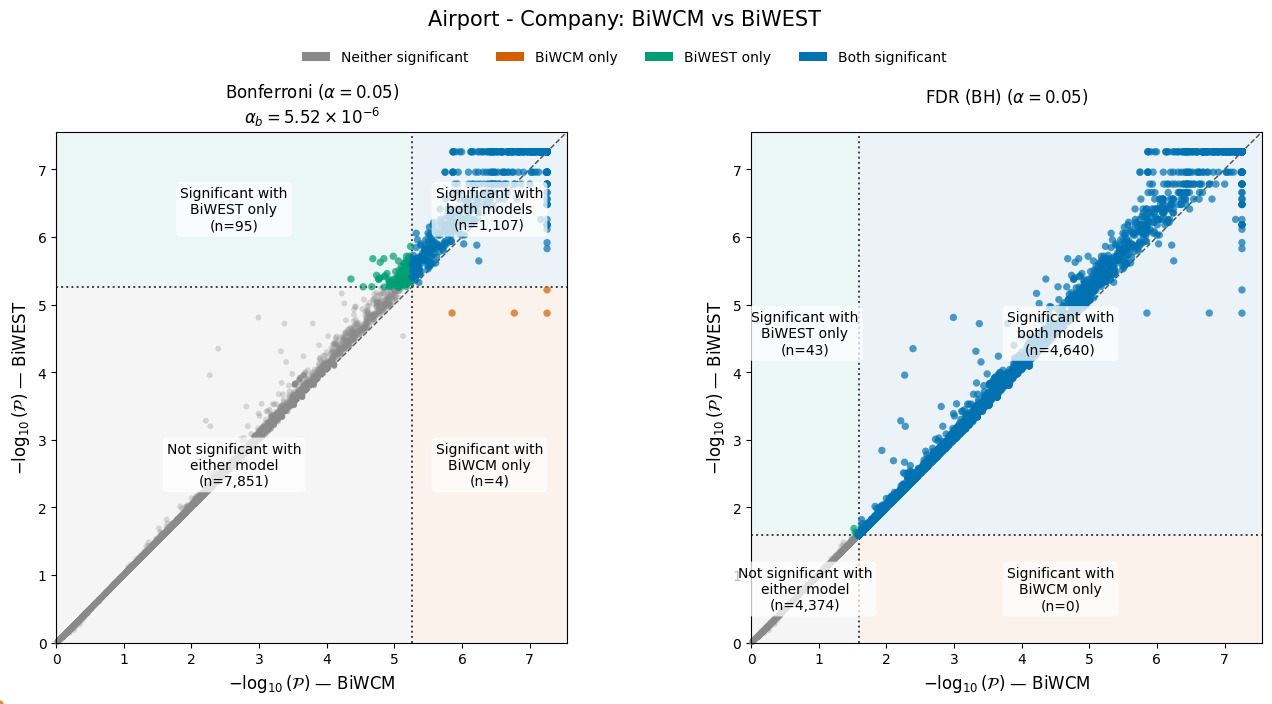}
    
    \caption{Comparison of the $p$-values obtained using the canonical BiWCM and the microcanonical BiWEST model for the bipartite Kato Plant-Pollinator (top) and Airport-Company (bottom) networks.}
    \label{fig:biwcm_biwest}
\end{figure}

In Figure \ref{fig:biwcm_biwest}, we compare the $p$-values obtained with the canonical method BiWCM and the microcanonical method BiWEST, both preserving only the strength sequence as a constraint. For the plant–pollinator network, we observe that, for relatively high $p$-values, there are no significant differences between the two methods, whereas for small $p$-values, close to the Bonferroni threshold, the estimates start to diverge. In fact, the backbones extracted from the plant–pollinator network differ under both Bonferroni and FDR corrections, with a Jaccard index of 0.60 for the FDR-corrected backbones, as reported in Table \ref{tab:jaccard_bipartite}.

\begin{figure}[ht]
    \centering
    \includegraphics[width=0.85\textwidth]{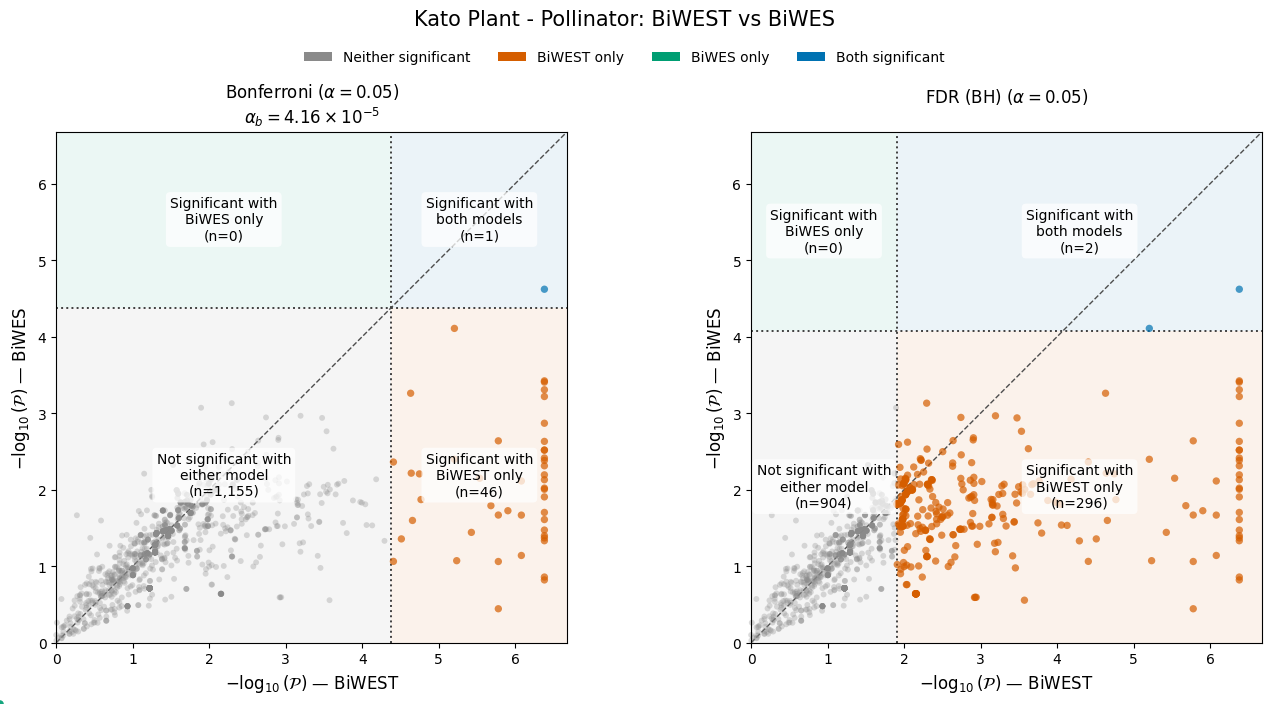}
    
    \vspace{0.3cm}
    
    \includegraphics[width=0.85\textwidth]{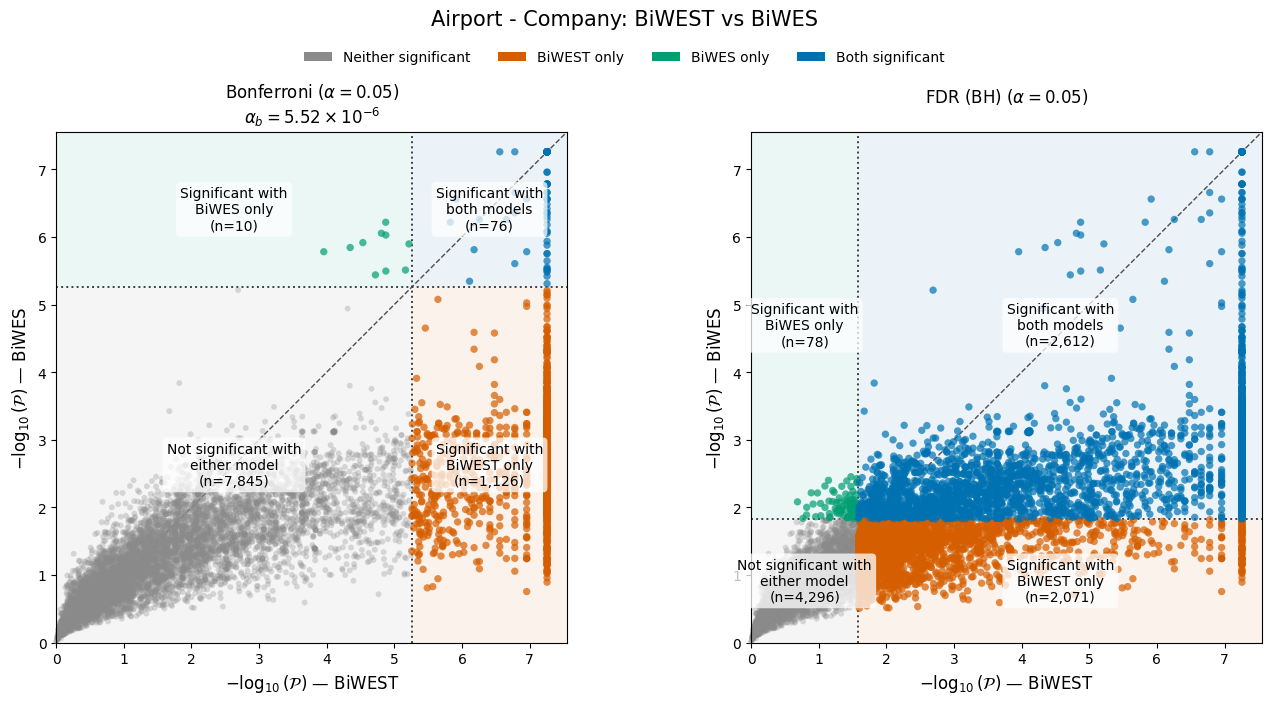}
    
    \caption{Comparison of the $p$-values obtained using the microcanonical BiWEST and BiWES models for the bipartite Kato Plant-Pollinator (top) and Airport-Company (bottom) networks.}
    \label{fig:biwest_biwes}
\end{figure}

The BiWCM solution was obtained using the Newton method, which achieved the prescribed gradient tolerance of $10^{-8}$ for both networks, indicating that the solver successfully converged to an optimal solution. Therefore, we believe that the differences in the $p$-value estimates are mainly due to ensemble inequivalence. Indeed, for some links, the estimated $p$-values differ by orders of magnitude, making it highly unlikely that these discrepancies can be explained by Monte Carlo estimation errors alone. This discrepancy is particularly evident for some links in the plant–pollinator network, which have low microcanonical $p$-values but substantially higher $p$-values under the canonical model. A similar effect of discrepancy on small $p$-values between microcanonical and canonical models was also observed in \cite{catalano2026null}. Although this effect is still present in the airport–company network, we once again observe that the differences become less pronounced as the number of links increases. Nevertheless, even in this case, the backbones obtained using the Bonferroni correction are slightly different, with a Jaccard index of 0.91. Using the FDR correction, the sets of statistically validated links are almost identical.

We also investigated the differences between the backbones obtained using BiWES and BiWEST by introducing the additional constraint of preserving the degree sequence. The results are reported in Figure \ref{fig:biwest_biwes}. As we have already noticed for one-mode networks, the model that simultaneously preserves the degree and strength sequences also behaves as a more restrictive version of the model that preserves only the strength sequence. For the plant–pollinator network, BiWES validates only one link under the Bonferroni correction and two links under the FDR correction, indicating that almost no statistically significant backbone is detected when simultaneously preserving the degree and strength sequences. In contrast, for the airport–company network, the backbone obtained using BiWEST is considerably larger than that obtained using BiWES. However, when applying the FDR correction, the set of links validated by BiWES is almost entirely contained within the set validated by BiWEST, with a Jaccard index of 0.54.

\begin{table}[H]
    \centering
    \renewcommand{\arraystretch}{1.25}
    \setlength{\tabcolsep}{4pt}
    \scriptsize

    \resizebox{\linewidth}{!}{%
    \begin{tabular}{ll | ccc | cc}
        \toprule
        & & \multicolumn{3}{c}{Jaccard Index}
        & \multicolumn{2}{c}{Runtime (Minutes)} \\
        \cmidrule(lr){3-5}
        \cmidrule(lr){6-7}
        Network & Correction
        & BiWES--BiWEST & BiWES--BiWCM & BiWEST--BiWCM
        & BiWES & BiWEST \\
        \midrule

        \multirow{2}{*}{Plant--Pollinator}
        & Bonferroni & 0.021 & 0.033 & 0.64
        & \multirow{2}{*}{13} & \multirow{2}{*}{10} \\
        & FDR & 0.0067 & 0.011 & 0.60
        & & \\

        \midrule

        \multirow{2}{*}{Airport--Company}
        & Bonferroni & 0.063 & 0.070 & 0.92
        & \multirow{2}{*}{1230} & \multirow{2}{*}{110} \\
        & FDR & 0.54 & 0.55 & 0.99
        & & \\

        \bottomrule
    \end{tabular}%
    }

    \caption{Jaccard similarity indices between statistically
    validated links for the Kato Plant--Pollinator and
    Airport--Company networks under Bonferroni and FDR
    corrections. Computational times are reported for
    the microcanonical methods BiWES and BiWEST.}
    \label{tab:jaccard_bipartite}
\end{table}

\subsection{Impact of Monte Carlo errors on backbone extraction}
One fundamental aspect that must be evaluated, for both bipartite and one-mode networks, is the impact of Monte Carlo estimation errors on the extracted backbones. In all our tests, we estimated the matrix $\mathcal{P}$ by sampling $2000|E|$ randomized networks. As discussed in Section \ref{sec:sample_size}, for this sample size, the uncertainty region in which a link may be misclassified under the Bonferroni correction is defined by the interval $0.82\alpha_b < \mathcal{P}_{ij} < 1.22\alpha_b$. In Table \ref{tab:mc_uncertainty}, we show that the fraction of links falling within the uncertainty region is less than $1\%$ for all tested networks and microcanonical methods. Nevertheless, it is also worth evaluating the fraction of statistically validated links that fall within this region. In this case, we observe that, with the exception of the C. elegans network validated using WES, the fraction of validated links within the uncertainty region is always below $5\%$. For the C. elegans network validated using WES, this percentage reaches $12.5\%$. However, this is mainly due to the fact that, in this case, the method is particularly restrictive, validating only 8 links, one of which has a $p$-value very close to the Bonferroni threshold. These results suggest that the proposed method can be considered reliable for real-world applications, despite the presence of Monte Carlo estimation errors. Indeed, the uncertainty region is relatively narrow, and the vast majority of estimated $p$-values fall outside this interval, indicating that the impact of Monte Carlo errors on the extracted backbones is limited.

\begin{table}[htbp]
    \centering
    \small
    \renewcommand{\arraystretch}{1.25}
    \setlength{\tabcolsep}{9pt}

    \begin{tabular}{llcc}
        \toprule
        Network & Method
        & All links (\%) & Validated links (\%) \\
        \midrule

        \multirow{2}{*}{\textit{C. elegans}}
        & WES  & 0.05 & 12.5 \\
        & WEST & 1.0 & 4.2 \\

        \midrule

        \multirow{2}{*}{Airport}
        & WES  & 0.04 & 0 \\
        & WEST & 0.3 & 2.3 \\

        \midrule

        \multirow{2}{*}{Plant--Pollinator}
        & BiWES  & 0 & 0 \\
        & BiWEST & 0.2 & 4.2 \\

        \midrule

        \multirow{2}{*}{Airport--Company}
        & BiWES  & 0.04 & 1.2 \\
        & BiWEST & 0.6 & 2.4 \\

        \bottomrule
    \end{tabular}

    \caption{Percentage of links falling within the
    Monte Carlo uncertainty region,
    $0.82\alpha_b < \mathcal{P}_{ij} < 1.22\alpha_b$,
    for the four networks and the corresponding
    microcanonical validation methods.
    The third column reports the percentage relative
    to all tested links, while the fourth column
    reports the percentage relative to the links
    validated under the Bonferroni correction.
    All $p$-values were estimated using
    $N_{\mathrm{run}}=2000|E|$ randomized networks.}

    \label{tab:mc_uncertainty}
\end{table}

\section{Conclusions}
In this work, we introduced a new method for the statistical validation of links in complex networks based on microcanonical sampling of random graphs. We derived the optimal sample size for the purpose of statistical link validation, i.e., the number $N_{run}$ of randomized graphs required to obtain a sufficiently accurate estimation of the $p$-values. Each sampled graph exactly preserves the imposed constraints. We tested our validation procedure using four different microcanonical methods: WES and BiWES, which simultaneously preserve the degree and strength sequences, and WEST and BiWEST, which preserve only the strength sequence. 

We compared the backbones obtained using microcanonical methods with those obtained using canonical methods that preserve the same sets of constraints on average, specifically comparing WES with ECM and BiWEST with BiWCM. The model ECM has some difficulties converging to the required precision using the suggested Newton's method \cite{vallarano2021fast}. For this reason, we employed the quasi-Newton method, which, however, does not guarantee convergence to the prescribed gradient tolerance. Nevertheless, most of the resulting $p$-values are similar to those obtained with the microcanonical WES model, except for links whose $p$-values lie close to the Bonferroni threshold, for which we observe substantially higher values in the canonical model.

For bipartite networks, instead, the BiWCM model was able to reach the prescribed gradient tolerance using the Newton method. However, we again observe substantial discrepancies for links with small $p$-values, particularly in the plant–pollinator network, which contains approximately 1,200 links. We attribute these discrepancies to ensemble inequivalence. Although ensemble inequivalence is known to persist even in the thermodynamic limit \cite{squartini2015breaking}, we observe that the discrepancies between the canonical and microcanonical $p$-values are still present in the Airport–Company network, which contains approximately 9,000 links, but are considerably less pronounced.

Although in this work we applied our validation method using null hypotheses based on the preservation of the degree and strength sequences, the proposed approach can also be applied to different sets of constraints. In the literature, several microcanonical methods have been developed to preserve a wide variety of network properties, such as the joint degree distribution \cite{stanton2012constructing} or the number of motifs in a graph \cite{fischer2015sampling}. More generally, developing a microcanonical algorithm that preserves a given set of constraints can be simpler than incorporating the same constraints into a canonical model, which typically requires solving a system of nonlinear equations. 

The main limitation of the proposed methodology is its computational time complexity, which scales as $O(|E|^2)$ and can lead to execution times ranging from several hours to days, depending on the number of links in the network and the number of CPU cores used.

All the code required to randomize networks, compute the $p$-value matrix $\mathcal{P}$, and extract statistically validated backbones is publicly available as a Python package at \cite{github_glaviano}.

\newpage
\bibliographystyle{unsrt} 
\bibliography{bibliography}
\end{document}